# Generation of Vortex Beams with Multiple Topological Charge Modes

**Xiaofei Li, Yuanyuan Liu, Ting Xiao, Mengxiao Shi, Haotian Zhang, Sigui Wu, Mingyuan Yang, Xiaomei Zhang[*] and Baifei Shen[†]**

Department of Physics, Shanghai Normal University, Shanghai 200234,

People’s Republic of China

## Abstract

Vortex beams with a spatial topological structure and multiple orbital angular momentum (OAM) modes have attracted considerable attention in laser-plasma interactions. Here, we propose a scheme that uses a multi-ring plasma light fan to generate vortex beams with multiple topological charge modes. Modulating the target thickness and partitioning it radially into rings controls the phase of the incident Gaussian beam across different radial regions. We used three-dimensional particle-in-cell simulations to examine the generation and propagation of the resulting beam. We find that the plasma light fan converts the incident Gaussian beam into a vortex beam containing multiple topological charge modes, with pronounced azimuthal modulation and a broad OAM spectrum. Increasing the number of rings introduces additional topological charge modes into the reflected light, enabling flexible control over the OAM mode composition. Under the same incident power, the vortex beam with a broad OAM spectrum markedly suppresses the stimulated Raman scattering signal relative to a Gaussian beam. This approach generates and controls high-intensity vortex beams with multiple topological charge modes directly through target design, and offers a route to suppressing laser-plasma instabilities using the OAM degree of freedom.

[*] Author to whom correspondence should be addressed. Electronic mail: zhxm@shnu.edu.cn

[†] Author to whom correspondence should be addressed. Electronic mail: bfshen@shnu.edu.cn

# Introduction

Since Allen et al. demonstrated in 1992 that a beam with a helical phase distribution can carry orbital angular momentum (OAM) [1], vortex beams have attracted broad interest for their distinctive phase structure and physical properties. A typical vortex beam carries the phase factor $\exp(il\varphi)$, where $l$ is the topological charge and $\varphi$ is the azimuthal angle. Each photon therefore carries an OAM of $l\hbar$. After extensive theoretical and experimental study, vortex beams have been applied in optical imaging [2, 3], quantum optics [4-6], particle manipulation [7], nonlinear optics [8, 9] and optical communications [10-12]. In experiments, vortex beams with a chosen topological charge are typically generated by converting a Gaussian beam with optical elements such as spatial light modulators [13], spiral phase plates [14], and q-plates [15, 16].

Beyond conventional vortex beams with a fixed topological charge, structured light fields composed of several different topological charge modes have been developed to obtain richer spatial structure and OAM properties. The light spring (LS) is a representative multimode structured light field. It establishes a correlation between frequency and topological charge, with different frequency components carrying different OAM, forming a vortex field with a spring-shaped intensity distribution and a broad OAM spectrum [17]. Such an LS can be formed by coherently superposing Laguerre-Gaussian (LG) beams with different central frequencies and different topological charge modes. In experiments, the required spatial phase and OAM have been imposed on each frequency component separately by spectral beam splitting, spatial light modulation and coherent beam combining, enabling controllable generation of LS [18, 19]. During high-order harmonic generation, different harmonic orders carry different OAM, which also allows helical light fields with a frequency-OAM correlation to be constructed [9, 20].

In recent years, with the development of high-power laser technology and structured light control methods, light fields with multiple OAM properties have been extended to high and even relativistic intensities. Longman et al. experimentally realized a relativistic intensity LS formed by two superposed LG beams, using spectral beam splitting, helical phase modulation and coherent recombination of a high-power broadband pulse [21]. This shows that fields with multiple topological charge modes can be extended to strong-field laser conditions and provides a basis for their application in laser-plasma interactions. Related studies indicate that structured light carrying OAM has considerable potential in particle acceleration [22-24], strong-field optics [25, 26], and the suppression and control of laser-plasma instabilities [27, 28]. Stimulated Raman scattering (SRS) is an important parametric instability in laser-plasma interactions. It can transfer laser energy to scattered light and an electron plasma wave, thereby lowering the efficiency of energy deposition [29]. Recent studies have shown that, compared with temporal and spatial incoherence of the driving laser [30-34], LS with a broad OAM spectrum can suppress the growth of SRS more effectively [27]. However, the generation of vortex beams with a broad OAM spectrum, such as LS, generally relies on several steps, including spectral beam splitting, independent phase modulation and precise coherent beam combining. These steps impose stringent demands on optical-path stability, phase synchronization and alignment accuracy, and they also face problems of system complexity and difficulties in energy scaling. Therefore, it remains important to explore a structurally simple method for generating vortex beams with multiple topological charge modes that can be applied directly under intense laser conditions.

Previous studies have shown that plasma targets with a spiral structure can modulate the phase of the reflected laser, convert a Gaussian laser into a high-intensity vortex beam, and allow the frequency and OAM of high-order harmonics to be controlled [35-38]. Building on this, we propose a new multi-ring plasma light fan structure to generate vortex beams with multiple topological charge modes. By continuously modulating the target thickness combined with radial partitioning into rings, the phase and spatial distribution of the reflected laser are controlled, so that the incident Gaussian beam is converted into a vortex field containing multiple topological charge modes. Using three-dimensional (3D) particle-in-cell (PIC) simulations, we studied the modulation of the incident laser by the multi-ring plasma light fan, analyzed the generation and propagation evolution of the vortex beam with multiple topological charge modes, and further characterized its spatial structure and OAM spectrum. On this basis, we compared the effect of the vortex beam with multiple topological charge modes and of a Gaussian beam on SRS during propagation in plasma under the same incident power. The results show that the vortex beam with multiple topological charge modes markedly suppresses the SRS backscatter signal. This work provides a new route for the direct generation and control of high-intensity vortex beams with multiple topological charge modes, and offers a new idea for controlling laser-plasma instabilities through structured spatial distributions and the OAM degree of freedom.

## Results

## Generation and evolution of vortex beams with multiple topological charge modes

We used 3D PIC simulations [39] to study the propagation and spatial structural evolution of the reflected light during the interaction between a Gaussian laser and a multi-ring plasma light fan, as illustrated in Fig. 1. The Gaussian laser pulse is normally incident on the surface of the fan along the central optical axis from negative $x$ and, after reflection, propagates along positive $x$. The incident wavelength is $\lambda = 1$ μm, with a super-Gaussian transverse envelope, a Gaussian temporal profile and an electric field linearly polarized along $y$. The normalized amplitude is $a_0 = eE_0/m_{\mathrm{e}}c\omega = 0.15$, where $E_0$ is the amplitude of the laser electric field, $c$ is the speed of light in vacuum, $e$ and $m_e$ are the electron charge and mass, respectively, $\omega = 2\pi c/\lambda$ is the central frequency. The pulse duration is 33.3 fs and the focal spot radius is $w = 12$ μm. Taking a two-ring plasma light fan as an example, the target consists of two concentric rings with different thickness modulation ranges. Their radii, $r_1 = 6.9$ μm and $r_2 = 14$ μm, were selected from the radial energy distribution of the incident fourth-order super-Gaussian beam so that the two rings receive nearly equal laser energy and the resulting OAM modes therefore have comparable energy fractions. For each ring, the thickness varies continuously with the azimuthal angle over the range 0 to $2\pi$. Because the optical path length varies with azimuthal position when the incident Gaussian light irradiates the fan target, the reflected light experiences a continuous phase modulation. The corresponding maximum thickness changes are $\Delta h_1 = \lambda/2$ and $\Delta h_2 = \lambda$, which produce reflected phase modulations of $2\pi$ and $4\pi$ and are expected to generate the OAM modes $|l| = 1$ and $|l| = 2$. To suppress laser transmission, a plasma substrate 0.8 μm thick is placed behind the rings. The plasma density is set to 100 $n_{\mathrm{c}}$, where $n_{\mathrm{c}} = 1.1 \times 10^{21}$ $\mathrm{cm}^{-3}$ is the critical density for a laser wavelength of 1 μm. The simulation domain is 30 μm × 70 μm × 70 μm with a 900 × 800 × 800 grid, and one macroparticle is placed in each grid cell. To reduce the computational domain and improve computational efficiency, a window moving at the speed of light c along the laser propagation direction ($x$) is used. The fan occupies $x = 4$–$6$ μm, is centered at $y = z = 0$, and has a maximum radius $r_2$ in the $yz$ plane.

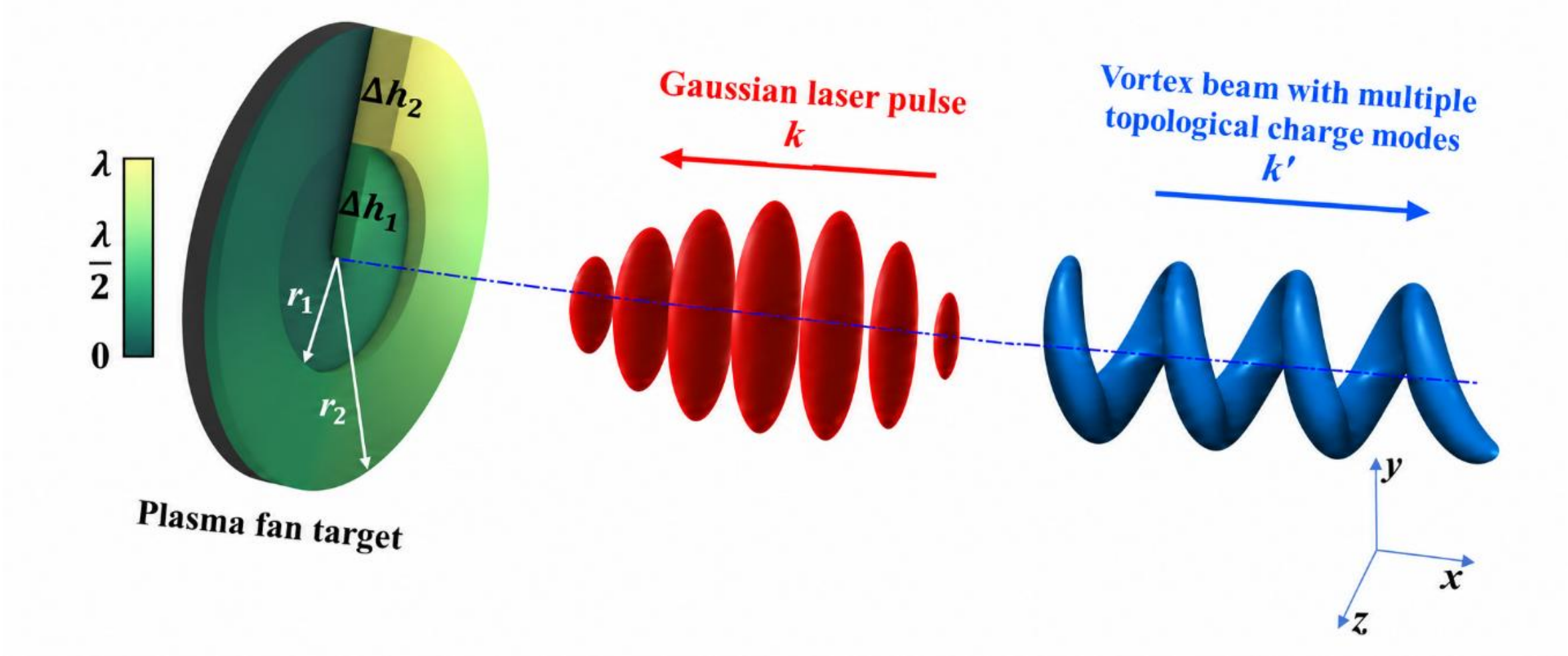

**Fig. 1.** Physical model of vortex beam generation using a multi-ring plasma light fan. A Gaussian laser pulse is normally incident along the central optical axis and, after reflection, forms a vortex beam containing multiple topological charge modes. Red and blue arrows mark the propagation directions of the incident and reflected light. The blue dashed line marks their common optical axis. The color bar represents the target thickness modulation from 0 to $\lambda$, with maximum modulations of $\lambda/2$ in the inner ring and $\lambda$ in the outer ring.

Under these conditions, the spatial field distribution of the Gaussian laser changes markedly after reflection from the multi-ring plasma light fan. As shown in Fig. 2(a), the electric field of the reflected light in the $xy$ plane ($z = 0$) exhibits a clear hollow structure, the characteristic spatial structure of a vortex beam. The electric field in the $yz$ plane at $x = 125$ μm, marked by the dashed line in Fig. 2(a), is shown in Fig. 2(b). The positive and negative field regions alternate along the azimuthal direction, and the overall pattern is clearly non-axisymmetric, reflecting the azimuthal phase variation and the OAM characteristics introduced by the target modulation. Fig. 2(c) further shows the 3D isosurface of the reflected light. Its transverse distribution not only retains the hollow feature but also exhibits a gapped, non-axisymmetric C-shaped structure, similar to the localized transverse intensity distributions of fractional vortex beams and LS.

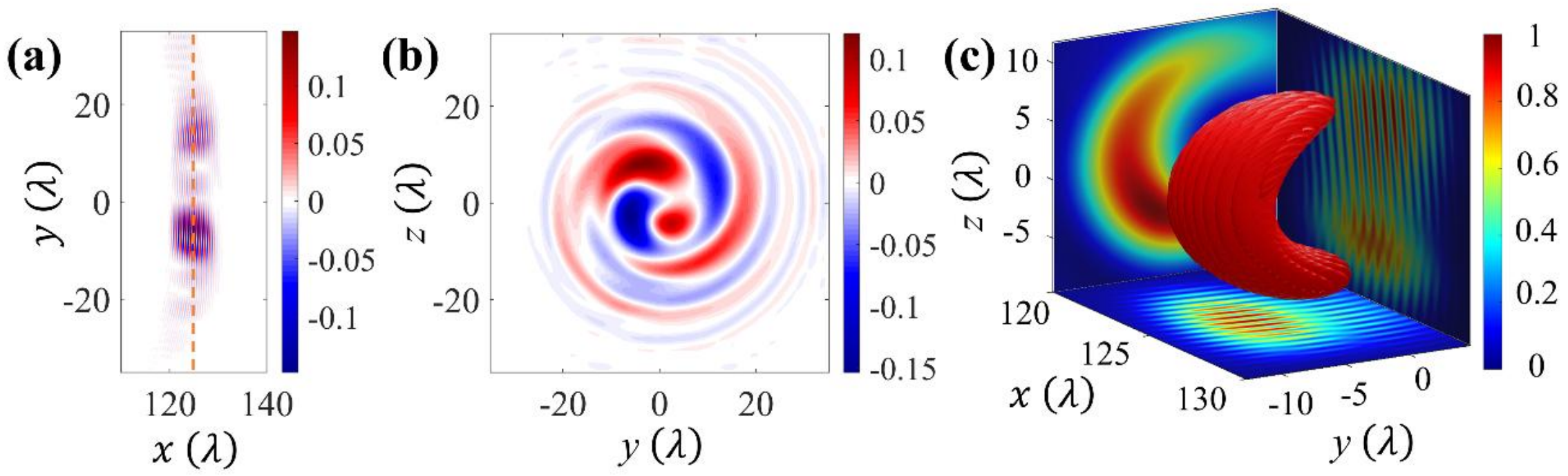

**Fig. 2.** Spatial structure of the light field at $150T$ after reflection. (a) Longitudinal electric field distribution in the $z = 0$ plane. The orange dashed line marks the transverse plane. (b) Electric field in the $yz$ plane at $x = 125$ μm indicated in Fig. 2(a). (c) 3D isosurface of the reflected intensity and its integrated projections on three orthogonal planes. The isosurface corresponds to 50% of the peak 3D intensity and each projection is normalized to its own maximum.

These results show that modulation by the two-ring plasma light fan leaves the reflected light with a clearly non-axisymmetric spatial structure. To analyze the features arising from this structural change, Fig. 3 presents the energy, OAM density and local OAM per photon of the reflected light in the $yz$ plane. As shown in Fig. 3(a), the energy distribution is strongly non-axisymmetric, with most of the energy concentrated in an arc-shaped region on the left. The OAM along the propagation direction can be calculated from the momentum density of the electromagnetic field as $L_{\mathrm{x}} = \int (\boldsymbol{r} \times \boldsymbol{P})_{\mathrm{x}} \, dV$, where $\boldsymbol{r}$ is the position vector relative to the beam centroid and $\boldsymbol{P}$ is the linear momentum of the field. Fig. 3(b) shows the OAM density normalized to its maximum absolute value and integrated along the propagation direction. The OAM density is concentrated in the high energy regions, indicating that these regions make the main contributions to the total OAM of the reflected light. Fig. 3(c) further shows the spatial distribution of the average OAM per photon near the peak intensity. It stays between $-1.7\hbar$ and $-1.3\hbar$, with a mean of $-1.5\hbar$. These results demonstrate that the two-ring plasma light fan can effectively control the energy distribution and the spatial distribution of the OAM of the reflected light.

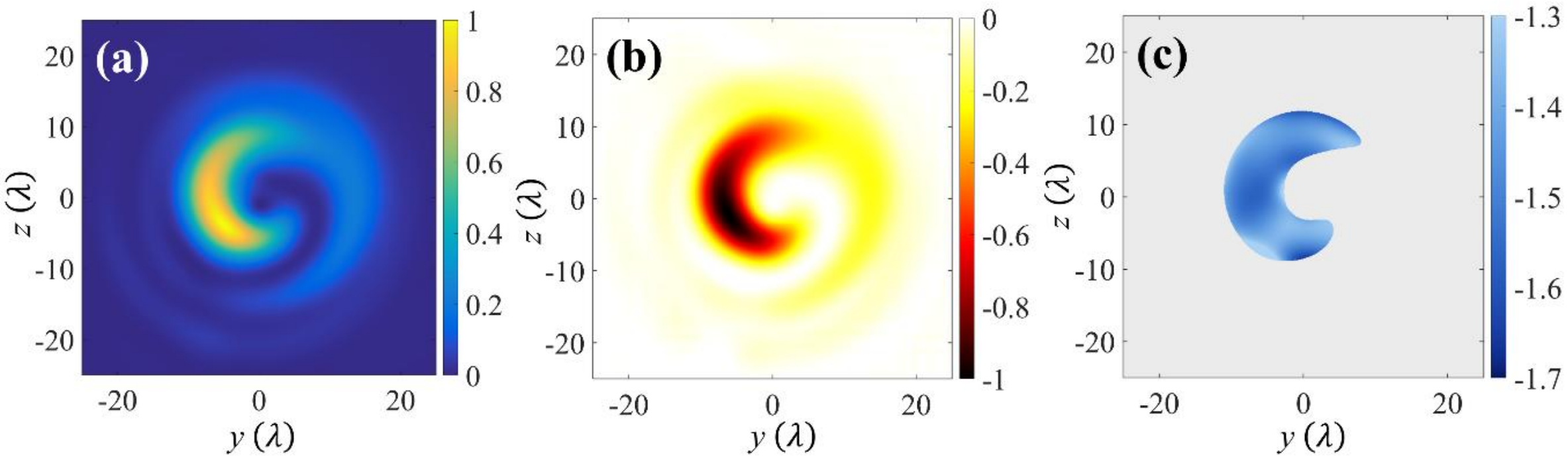

**Fig. 3.** Spatial energy and OAM distributions of the reflected light. (a) Energy distribution, normalized to its maximum. (b) OAM density distribution, normalized to its maximum absolute value. (c) Local OAM per photon (in units of $\hbar$), plotted only where the energy in (a) is at least 25% of its maximum.

Fig. 4 further analyzes the reflected light in terms of the evolution of the average OAM per photon and the composition of the topological charge modes. As shown in Fig. 4(a), the OAM per photon is close to zero before the Gaussian laser reaches the fan, indicating that the initial Gaussian beam carries essentially no OAM. As the laser interacts with the fan and completes its reflection, the average OAM per photon of the reflected light increases gradually and stabilizes after about $120T$ at approximately $-1.5\hbar$. This indicates that the reflected light acquires a stable OAM as the Gaussian laser is reflected from the fan surface and its spatial structure is reconstructed. To analyze the OAM mode composition further, the field distribution along the azimuthal direction is Fourier-decomposed to obtain the energy fractions of the modes with different topological charges $l$, as depicted in Fig. 4(b). The energy is concentrated in $l = -1$ and $l = -2$, which correspond to the $2\pi$ and $4\pi$ azimuthal phase modulations produced by the thickness variations of the inner and outer rings, in agreement with the design. The average OAM associated with this mode composition agrees with the stabilized value of $-1.5\hbar$ in Fig. 4(a), further confirming that the two-ring plasma light fan imparts a stable OAM to the incident Gaussian light and forms a vortex beam containing two topological charge modes.

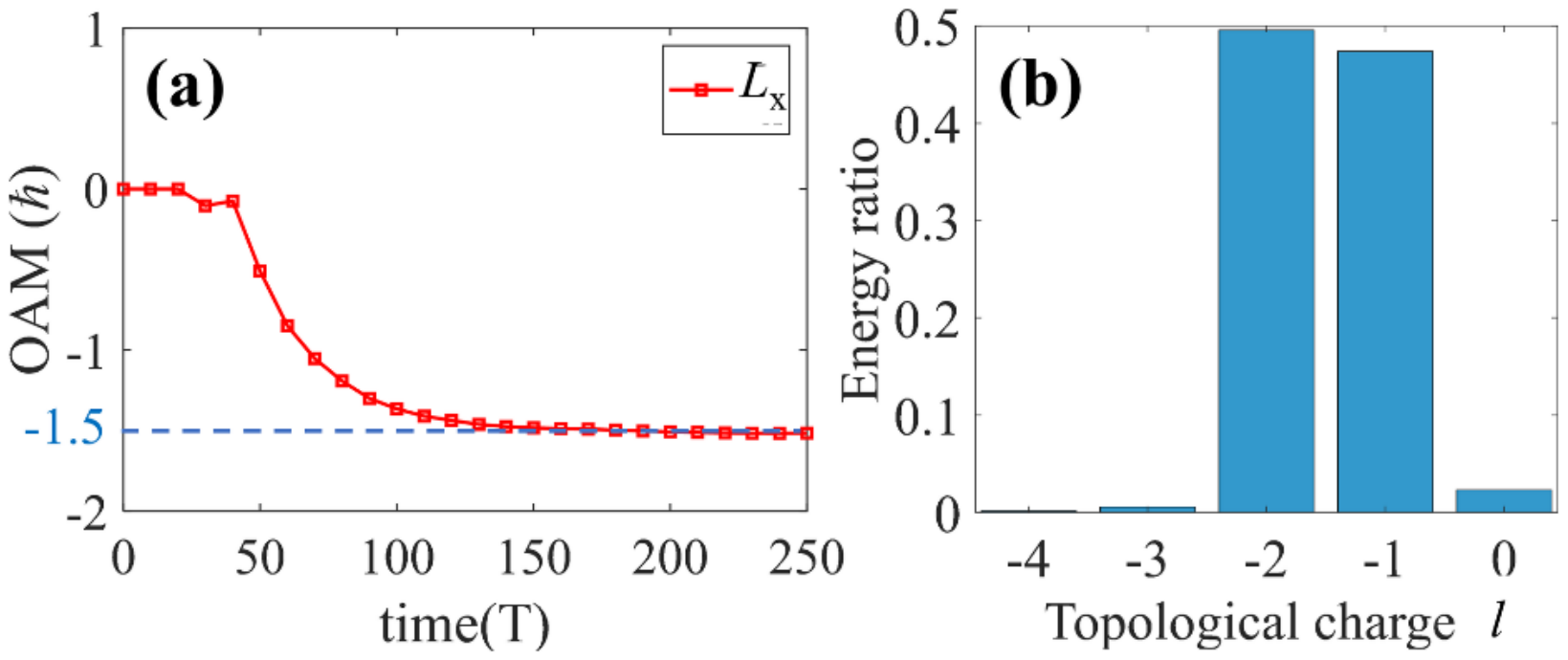

**Fig. 4.** OAM characteristics of the reflected light. (a) Temporal evolution of the OAM. (b) Energy fractions of modes with different topological charges $l$. The reflected light is dominated by $l = -1$ and $l = -2$, and its average OAM per photon stabilizes near $-1.5\hbar$.

To examine the ability of the multi-ring plasma light fan to control the OAM modes of the reflected light, the fan was extended from two rings to three rings while the incident focal spot and all other simulation parameters were kept unchanged. An additional outer ring with a thickness of $\Delta h_3 = 3\lambda/2$ was introduced, so that the three rings impart azimuthal phase modulations of $2\pi$, $4\pi$ and $6\pi$, expected to correspond to $|l| = 1$, $|l| = 2$ and $|l| = 3$. The corresponding radial positions are $r_1 = 5$ μm, $r_2 = 8.3$ μm and $r_3 = 14$ μm. Fig. 5 shows the spatial structure and OAM characteristics of the reflected light for the three-ring configuration. Fig. 5(a) illustrates that the reflected light still retains a hollow and non-axisymmetric spatial structure. Compared with the two-ring plasma light fan, the reflected light from the three-ring plasma light fan has a more concentrated high-intensity region and exhibits stronger spatial localization. As shown in Fig. 5(b), the average OAM of the reflected light stabilizes after about 120$T$ at approximately $-2\hbar$. The mode decomposition in Fig. 5(c) shows that the energy of the reflected light is mainly concentrated in $l = -1$, $l = -2$ and $l = -3$. Weighting the modes by their energy fractions gives an average OAM of about $-2\hbar$, consistent with the stabilized value in Fig. 5(b). These results show that, after a third thickness modulation region is added, the OAM modes of the reflected light are extended from two dominant modes to three, forming a vortex beam with multiple topological charge modes and an average OAM per photon of about $-2\hbar$. On this basis, increasing the number of modulation regions is expected to produce vortex beams containing more topological charge modes.

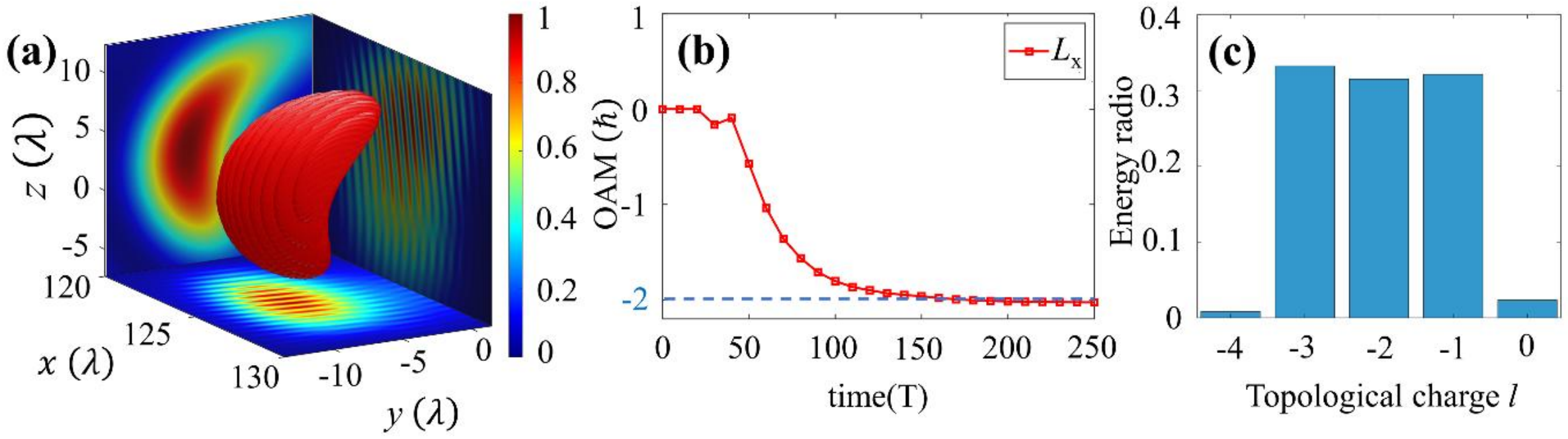

**Fig. 5.** Spatial structure and orbital angular momentum characteristics of the reflected light. (a) 3D isosurface of the reflected light intensity and its integrated projections on three orthogonal planes. The isosurface corresponds to 50% of the peak value of the 3D intensity distribution. Each integrated projection is normalized to its own maximum value. (b) Temporal evolution of $L_x$. (c) Energy fractions for different topological charges $l$. The average OAM per photon is about $-2\hbar$ and the energy is concentrated in $l = -1$, $-2$ and $-3$.

It is worth noting that the multi-ring plasma light fan can generate vortex beams with multiple topological charge modes not only in the reflection configuration but also in the transmission configuration. In addition, adjusting the radii of the different rings changes the distribution of the incident laser energy among the rings and thus controls the relative fractions of the different topological charge modes in the reflected or transmitted light. Therefore, the annular radii can be appropriately designed to adjust the mode composition and energy distribution.

## Suppression of stimulated Raman scattering

The results above indicate that the multi-ring plasma light fan converts an incident Gaussian beam into a vortex beam with multiple OAM modes and transverse spatial modulation. Previous studies have shown that structured light with an OAM spread can effectively reduce the SRS growth rate, and that the suppression becomes stronger as the topological charge spread increases [27]. The vortex beam with multiple topological charge modes generated here also exhibits an OAM spectrum with pronounced broadening. On this basis, we further examined how this structured light affects SRS during its propagation in plasma. Because the structured light requires a certain propagation distance after reflection to develop a stable spatial distribution and OAM mode composition, the reflected electromagnetic field containing the $l = -1$ and $l = -2$ modes obtained in the previous simulation was extracted and injected continuously into a low-density plasma from the boundary of the computational domain as an external laser field, while its spatial amplitude and phase structure were preserved. The new simulation uses a fixed window of 50 μm × 70 μm × 70 μm with a 1000 × 800 × 800 grid. The plasma occupies $x$ = 10–50 μm with an electron density of $n_e = 0.1\ n_c$. Since the power of the reflected structured light is slightly lower than that of the incident laser, a long-pulse Gaussian laser with a normalized amplitude of $a_0 = 0.132$ was used as a reference to compare the suppression of SRS by this structured light with that by a Gaussian beam, so that its power matched that of the reflected vortex beam. All other simulation parameters were kept identical. By comparing the evolution of the scattered light and the SRS intensity under the two drive conditions, we analyzed the effect of the vortex beam with multiple topological charge modes on SRS.

To compare SRS driven by the Gaussian beam and by the vortex beam, Fig. 6 shows the temporal evolution of the backscattered spectra under the two incident conditions. Under the same incident power and plasma parameters, the scattered signal of the Gaussian drive begins to increase markedly after $t \approx 100T$ and forms a strong spectral peak near $k_x/k_0 \approx 0.6$–$0.7$, then reaches a maximum and gradually decreases, as shown in Fig. 6(a). For $n_e = 0.1\ n_c$, the electron plasma frequency satisfies $\omega_{pe}/\omega_0 = (n_e/n_c)^{1/2} \approx 0.316$. According to the frequency-matching condition for backward SRS, $\omega_s \approx \omega_0 - \omega_{pe}$, one obtains $\omega_s \approx 0.684\omega_0$. Combining this with the electromagnetic dispersion relation in plasma, the normalized wavenumber of the scattered light is $k_s/k_0 = [(\omega_s/\omega_0)^2 - n_e/n_c]^{1/2} \approx 0.61$, which agrees with the wavenumber range of the main scattered signal in Fig. 6(a) and indicates that this spectral peak originates mainly from backward SRS. In contrast, under the vortex beam drive the scattered signal in the same wavenumber range not only appears markedly later but also has a much lower intensity, as depicted in Fig. 6(b). For the Gaussian drive the scattered signal rises rapidly after about 100 $T$ and forms a strong spectral peak, whereas under the vortex beam drive a clear scattered signal emerges only after about 115–120 $T$ and its peak intensity is markedly lower than in the Gaussian case. Since the incident power, plasma parameters and spectral intensity scale are the same in the two cases, this result indicates that the vortex beam with multiple topological charge modes can effectively delay and weaken the development of backward SRS. Such a vortex beam has a richer transverse spatial distribution and multiple OAM modes. The superposition of these spatial modes changes the spatial overlap and coherent coupling among the pump light, the scattered light and the electron plasma wave, which is unfavorable to sustained coherent growth of SRS.

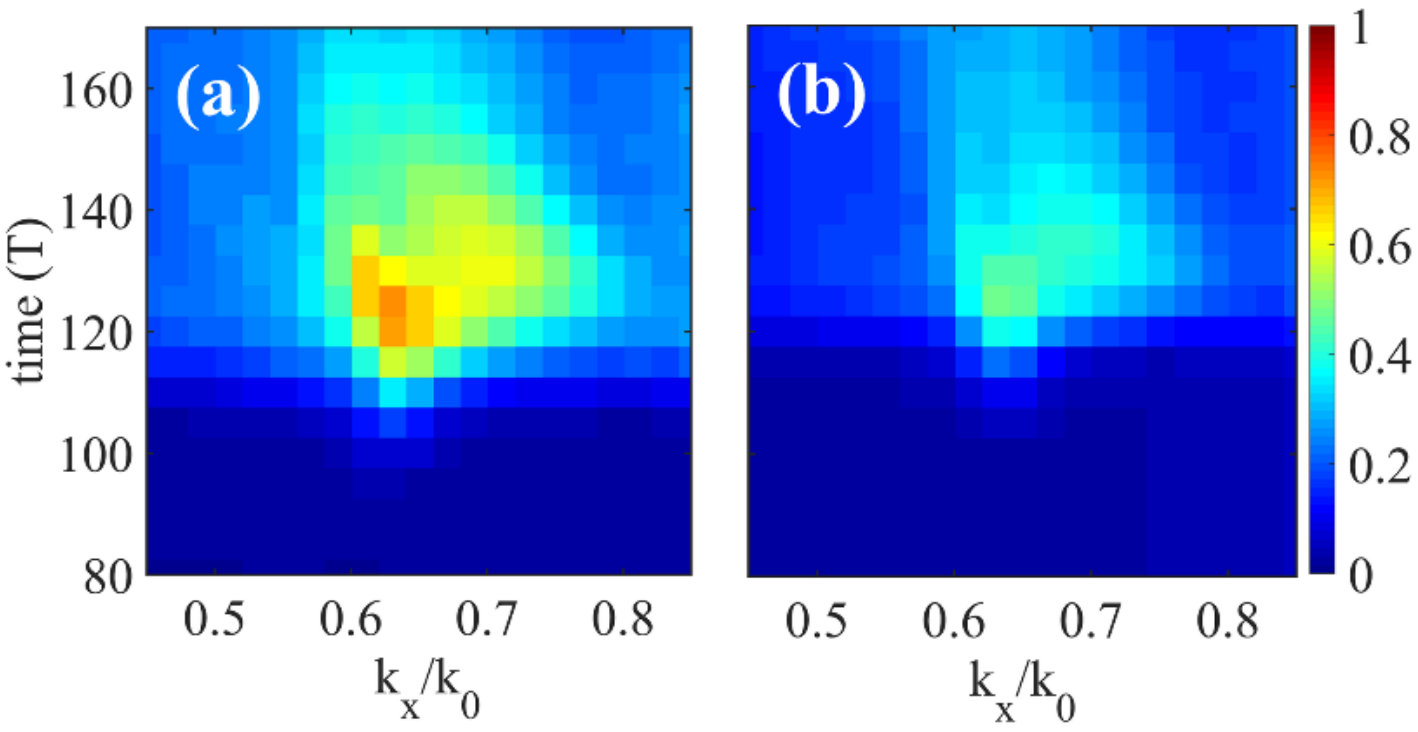

**Fig. 6.** Temporal evolution of the scattered light spectra under different incident laser conditions. (a) Long-pulse Gaussian laser. (b) Long-pulse vortex beam with multiple topological charge modes. Both drives have the same incident power and the plasma electron density is $n_e = 0.1\ n_c$. Spectral intensities in both panels are normalized by the same factor.

## Conclusion

Based on 3D PIC simulations, we propose a method that uses a multi-ring plasma light fan to generate vortex beams with multiple topological charge modes, and we examine its suppression of SRS. The results show that the incident laser, after reflection from the multi-ring plasma light fan, forms a vortex beam with multiple topological charge modes and a broad OAM spectrum. For the two-ring structure, the reflected light mainly contains the $l = -1$ and $l = -2$ modes, with an average OAM per photon of about $-1.5\hbar$. After extension to the three-ring structure, the dominant modes increase to $l = -1$, $l = -2$ and $l = -3$, with an average OAM per photon of about $-2\hbar$, showing that the OAM mode composition can be controlled by adjusting the fan structure. Under the same incident power, compared with a Gaussian beam, the vortex beam with multiple topological charge modes markedly suppresses the SRS backscatter signal. This method provides a new route for generating high-intensity vortex beams with multiple OAM modes and for controlling laser-plasma instabilities.

## Acknowledgements

This study was supported by the National Natural Science Foundation of China (grant numbers 12475247, 12535015).

## References

[1] Allen L., Beijersbergen M.W., Spreeuw R.J.C. and Woerdman J.P. 1992 *Phys. Rev. A* **45** 8185–8189

[2] Barcons Planas X., Ordóñez A., Lewenstein M. and Maxwell A.S. 2022 *Phys. Rev. Lett.* **129** 233201

[3] Bégin J.-L., Karimi E., Corkum P., Brabec T. and Bhardwaj R. 2025 *Nat. Commun.* **16** 2467

[4] Liu Z.-F. *et al.* 2022 *Phys. Rev. Lett.* **129** 263602

[5] Wang Q., Lyu D., Liu J. and Wang J. 2024 *Phys. Rev. Lett.* **133** 140601

[6] Fickler R., Lapkiewicz R., Plick W.N., Krenn M., Schaeff C., Ramelow S. and Zeilinger A. 2012 *Science* **338** 640–643

[7] He M., Liang Y., Yun X., Wang Z., Zhao T., Wang S., Bianco P.R. and Lei M. 2023 *Photonics Res.* **11** 27–34

[8] Kong F. *et al.* 2017 *Nat. Commun.* **8** 14970

[9] Rego L. *et al.* 2019 *Science* **364** eaaw9486

[10] Padgett M. and Bowman R. 2011 *Nat. Photonics* **5** 343–348

[11] Dai M., Wang C., Sun F. and Wang Q.J. 2024 *Nat. Commun.* **15** 5396

[12] Chen S. *et al.* 2025 *Adv. Photonics* **7** 044001

[13] Ohtake Y., Ando T., Fukuchi N., Matsumoto N., Ito H. and Hara T. 2007 *Opt. Lett.* **32** 1411–1413

[14] Beijersbergen M.W., Coerwinkel R.P.C., Kristensen M. and Woerdman J.P. 1994 *Opt. Commun.* **112** 321–327

[15] Marrucci L., Manzo C. and Paparo D. 2006 *Phys. Rev. Lett.* **96** 163905

[16] Karimi E., Piccirillo B., Marrucci L. and Santamato E. 2009 *Opt. Lett.* **34** 1225–1227

[17] Pariente G. and Quéré F. 2015 *Opt. Lett.* **40** 2037–2040

[18] Piccardo M. *et al.* 2023 *Nat. Photonics* **17** 822–828

[19] Cruz-Delgado D., Yerolatsitis S., Fontaine N.K., Christodoulides D.N., Amezcua-Correa R. and Bandres M.A. 2022 *Nat. Photonics* **16** 686–691

[20] Hernández-García C., Picón A., San Román J. and Plaja L. 2013 *Phys. Rev. Lett.* **111** 083602

[21] Longman A., Attiyah D., Grace E.S., Gardner C., Suratwala T., Tham G., Harthcock C., Fedosejevs R. and Dollar F. 2026 *Nat. Photonics* **20** 843–849

[22] Vieira J., Mendonça J.T. and Quéré F. 2018 *Phys. Rev. Lett.* **121** 054801

[23] Guo Y., Zhang X., Shen B. and Tajima T. 2024 *High Power Laser Sci. Eng.* **12** e72

[24] Mendonça J.T., Vieira J., Willim C. and Fedele R. 2022 *Front. Phys.* **10** 995379

[25] Shi Y., Vieira J., Trines R.M.G.M., Bingham R., Shen B.F. and Kingham R.J. 2018 *Phys. Rev. Lett.* **121** 145002

[26] Mendonça J.T. 2024 *Photonics* **11** 448

[27] Guo Y., Zhang X., Xu D., Guo X., Shen B. and Lan K. 2023 *Matter Radiat. Extremes* **8** 035902

[28] Yin H., Zhao Y., Zhao B. and Shen B. 2025 *Plasma Phys. Control. Fusion* **67** 045022

[29] Mendonça J.T., Thidé B. and Then H. 2009 *Phys. Rev. Lett.* **102** 185005

[30] Albright B.J., Yin L. and Afeyan B. 2014 *Phys. Rev. Lett.* **113** 045002

[31] Moody J.D., MacGowan B.J., Rothenberg J.E., Berger R.L., Divol L., Glenzer S.H., Kirkwood R.K., Williams E.A. and Young P.E. 2001 *Phys. Rev. Lett.* **86** 2810–2813

[32] Guzdar P.N., Liu C.S. and Lehmberg R.H. 1991 *Phys. Fluids B* **3** 2882–2888

[33] Zhao Y., Yu L.-L., Zheng J., Weng S.-M., Ren C., Liu C.-S. and Sheng Z.-M. 2015 *Phys. Plasmas* **22** 052119

[34] Zhao Y., Weng S., Sheng Z. and Zhu J. 2019 *Plasma Phys. Control. Fusion* **61** 115008

[35] Shi Y., Shen B., Zhang L., Zhang X., Wang W. and Xu Z. 2014 *Phys. Rev. Lett.* **112** 235001

[36] Tang X., Hao J. and Shi Y. 2024 *High Power Laser Sci. Eng.* **12** e86

[37] Porat E., Lightman S., Cohen I. and Pomerantz I. 2022 *J. Opt.* **24** 085501

[38] Trines R., Schmitz H., King M., McKenna P. and Bingham R. 2024 *Nat. Commun.* **15** 6878

[39] Arber T.D. *et al.* 2015 *Plasma Phys. Control. Fusion* **57** 113001